%% file: main.tex
\documentclass[sigconf]{acmart}
\usepackage{multirow}
\usepackage{enumitem} 
\usepackage{dsfont}
\definecolor{emphasisred}{HTML}{C62828}

\copyrightyear{2027}
\acmYear{2027}
\setcopyright{cc}
\setcctype{by}
\acmConference[WSDM 2027] {Proceedings of the Twentieth ACM International Conference on Web Search and Data Mining}{February 15--19, 2027}{Hong Kong, Hong Kong.}
\acmBooktitle{Proceedings of the Twentieth ACM International Conference on Web Search and Data Mining (WSDM 2027), February 15--19, 2027, Hong Kong, Hong Kong}
\acmISBN{979-8-4007-3117-4/2027/02}
\acmDOI{10.1145/3862322.3863736}
\usepackage{etoolbox}
\makeatletter
\patchcmd{\maketitle}
  {\acmConference@shortname, \acmConference@venue}
  {\acmConference@shortname, \acmConference@date, \acmConference@venue}
  {}
  {\PackageError{datepatch}
    {Failed to restore conference date}
    {Check the acmart version and maketitle definition.}}
\makeatother

\graphicspath{{./images/}}

\begin{document}

\title{Improving Sequential Recommendation through Reinforced Serendipitous Guidance from LLMs}

\author{Hongxi Cui}
\affiliation{%
  \institution{Shandong University}
  \city{Qingdao}
  \country{China}}
\email{cuihongxi@mail.sdu.edu.cn}

\author{Yijia Sun}
\affiliation{%
  \institution{Kuaishou Technology}
  \city{Beijing}
  \country{China}}
\email{sunyijia@kuaishou.com}

\author{Xuri Ge}
\affiliation{%
  \institution{Shandong University}
  \city{Jinan}
  \country{China}}
\email{xuri.ge@sdu.edu.cn}

\author{Jiyuan Yang}
\affiliation{%
  \institution{Shandong University}
  \city{Qingdao}
  \country{China}}
\email{jiyuan.yang@mail.sdu.edu.cn}

\author{Shiguang Wu}
\affiliation{%
  \institution{University of Amsterdam}
  \city{Amsterdam}
  \country{Netherlands}}
\email{s.wu@uva.nl}

\author{Zhumin Chen}
\affiliation{%
  \institution{Shandong University}
  \city{Jinan}
  \country{China}}
\email{chenzhumin@sdu.edu.cn}

\author{Qiang Luo}
\affiliation{%
  \institution{Kuaishou Technology}
  \city{Beijing}
  \country{China}}
\email{luoqiang@kuaishou.com}

\author{Yiyu Wang}
\affiliation{%
  \institution{Kuaishou Technology}
  \city{Beijing}
  \country{China}}
\email{liubin21@kuaishou.com}

\author{Ruiming Tang}
\affiliation{%
  \institution{Kuaishou Technology}
  \city{Beijing}
  \country{China}}
\email{tangruiming@kuaishou.com}

\author{Han Li}
\affiliation{%
  \institution{Kuaishou Technology}
  \city{Beijing}
  \country{China}}
\email{lihan08@kuaishou.com}

\author{Xin Xin}
\affiliation{%
  \institution{Shandong University}
  \city{Jinan}
  \country{China}}
\email{xinxin@sdu.edu.cn}
\authornote{Corresponding author.}

\renewcommand{\shortauthors}{Cui et al.}
\newcommand{\headernodot}[1]{\vspace*{1mm}\noindent\textbf{#1}}
\newcommand{\header}[1]{\headernodot{#1.}}


\input{sections/abstract}

\ccsdesc[500]{Information systems~Recommender systems}
\ccsdesc[500]{Information systems~Retrieval models and ranking}
\ccsdesc[500]{Information systems~Language models}

\keywords{Sequential Recommendation; Serendipity Recommendation; Large Language Models; Reinforcement Learning}


\maketitle

\input{sections/introduction}

\input{sections/related_works}

\input{sections/preliminaries}

\input{sections/method}

\input{sections/experienments}

\input{sections/conclusion}
\input{sections/ethical_con}

\balance
\bibliographystyle{ACM-Reference-Format}

\bibliography{references.bib}




\end{document}

%% file: sections/abstract.tex
\begin{abstract}

Serendipity recommendation aims to introduce unexpected yet interesting items to broaden user interests, mitigating filter bubbles and improving long-term system profits. 
While recent studies have explored Large Language Models (LLMs) for serendipitous recommendation, existing methods still 
fail to: (1) achieve low-latency exploration over a large scale of items due to the high cost of LLMs; and (2) effectively integrate serendipitous exploration with the exploitation of collaborative signals.

To address the above limitations, we propose RESELL, a novel framework to improve sequential recommendation via \underline{\textbf{re}}inforced \underline{\textbf{se}}rendipitous guidance from \underline{\textbf{LL}}Ms.
Specifically, RESELL first utilizes a teacher LLM to perform serendipitous intent reasoning from historical interactions. Then, a student LLM is trained upon the reasoning trajectories and reinforcement learning (RL) based on the recall of serendipitous items. The student LLM then serves as the model to infer serendipitous user intents. Finally, a lightweight sequential recommender (e.g., SASRec) is fine-tuned through RL to align with the serendipitous intent guidance from the student LLM, successfully integrating serendipitous exploration with sequential collaborative signals.
For serving, only the fine-tuned lightweight sequential recommender is utilized to generate recommendation, without any heavy LLM computation. 
Experiments on four real-world datasets show that RESELL effectively improves the sequential recommender, significantly boosting recommendation serendipity while maintaining superior overall accuracy. Codes are publicly accessible via \url{https://github.com/hongxicui111-eng/RESELL}.




\end{abstract}

%% file: sections/introduction.tex
\section{Introduction}
Sequential recommendation (SR), which models historical user interactions as time-ordered sequences \cite{kang2018selfattentivesequentialrecommendation, Wang_2019,sun2019bert4recsequentialrecommendationbidirectional}, has attracted substantial attention, since SR can effectively capture the dynamic evolution of user preferences.
Conventional SR models are usually trained to perform the next-item prediction task, in which the core objective is to maximize the 
auto-regressive probability of historical interactions. 
However, such a greedy fitting paradigm has a fatal limitation: the model is inclined to overfit high-frequency patterns in historical behaviors, leading to severe information homogenization, and thus trapping users in increasingly narrow filter bubbles \cite{10.1145/2566486.2568012, Ge_2020}.
This not only diminishes user experience of discovering novel items, but also, in the long term, undermines platform retention and the overall health of recommender systems \cite{10.1145/2843948}.

\header{Serendipity Recommendation} To overcome the above limitations, serendipity recommendation has been studied as an important exploration mechanism to broaden user interests. 
Unlike merely pursuing novelty or diversity, serendipity recommendation emphasizes a delicate combination of unexpectedness and relevance/usefulness \cite{10.1145/2926720,10.1016/j.knosys.2016.08.014}. 
It requires that the recommendation results deviate substantially from the user’s established historical distribution, creating a sense of surprise, while still aligning with the user’s latent interests in a deeper sense and thus retaining practical usefulness.

Recently, Large Language Models (LLMs) have been widely utilized to improve recommender systems, using rich semantic knowledge and strong reasoning ability \cite{wu2024surveylargelanguagemodels, Fan2023RecommenderSI}.
Several studies have attempted to incorporate LLMs into serendipity recommendation. For instance, SerenGPT \cite{xi2025burstingfilterbubbleenhancing} explored the potential of LLMs as generators for serendipitous recommendation, while SerenPrompt \cite{10.1145/3664190.3672521} and SOLAR \cite{yuan-etal-2025-solar} investigated prompt-based reranking to introduce serendipity into recommendation lists. 

\begin{figure}
    \centering
\includegraphics[width=\columnwidth,keepaspectratio]{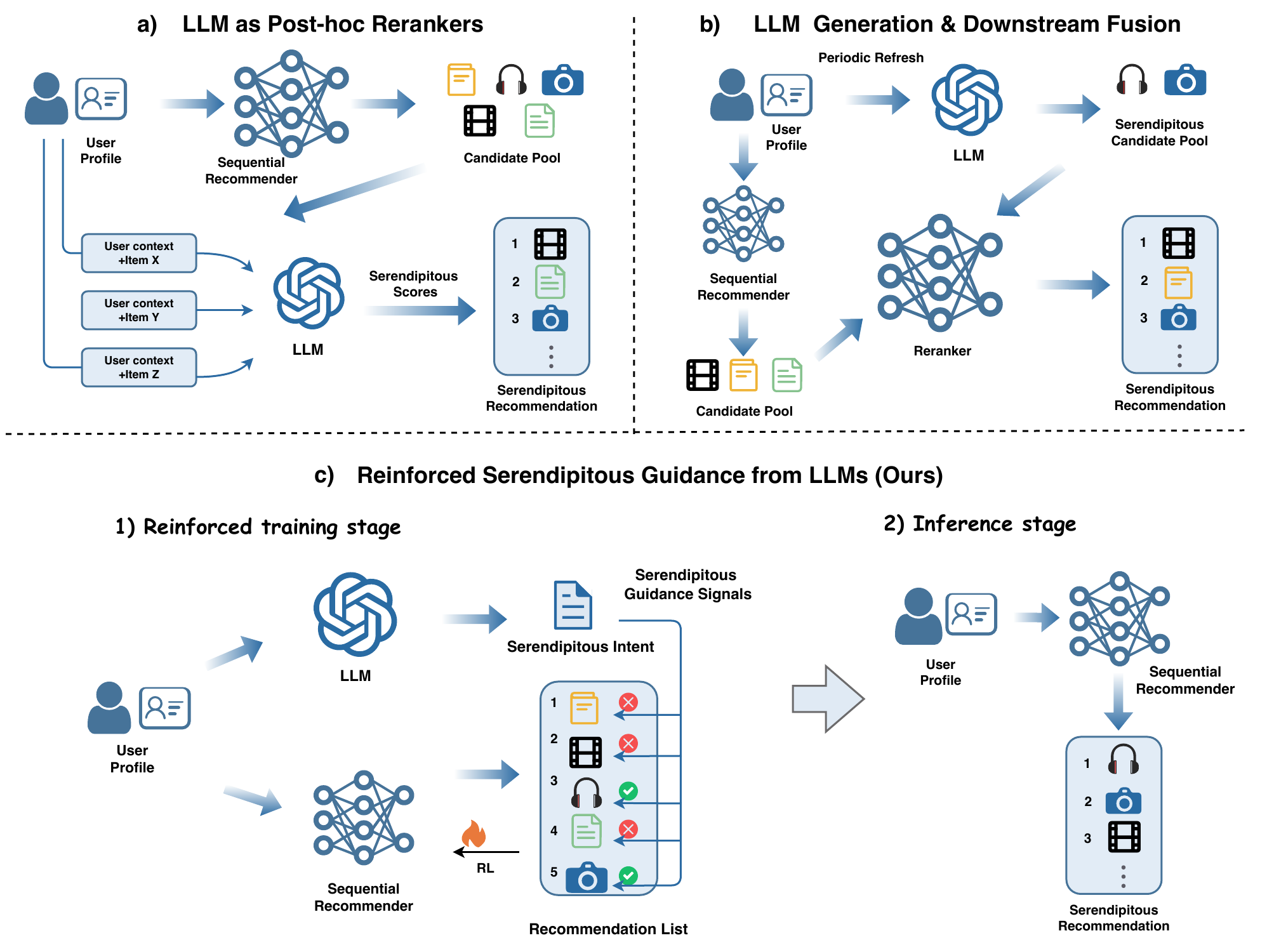}
    \caption{ \textbf{Comparison of three paradigms of incorporating LLMs for serendipity recommendation}.
    (a) LLMs as post-hoc rerankers; (b) LLM generation and downstream fusion; (c) Our method, which unifies serendipity exploration and collaborative exploitation in a reinforced recommender training stage. During recommender serving, no LLM is involved in our method to avoid extra inference cost.}
    \label{fig:methods}
    \vspace{-0.3cm}
\end{figure}

\header{Existing Challenges}
However, existing LLM-based serendipity recommendation methods still suffer from the following limitations:

\emph{Suboptimal Paradigm of Decoupled Exploration and Exploitation.}
Existing LLM-based serendipity recommendation methods largely follow decoupled paradigms to conduct serendipity exploration and exploitation of collaborative signals. For example, some methods \cite{yuan-etal-2025-solar} use LLMs to rerank candidates from conventional recommenders, as shown in Fig.~\ref{fig:methods}(a); while others \cite{10.1145/3664190.3672521} use LLMs to generate serendipitous candidates, which are then fused with items from collaborative filtering-based sequential recommenders for downstream reranking, as shown in Fig.~\ref{fig:methods}(b). 
Both types of methods defer the interaction between exploration and exploitation to a post-hoc stage, rather than conducting them jointly in a unified recommender training framework. 

\emph{Inference Inefficiency and Capacity Upper Bound.}
Existing LLM-based serendipity recommendation methods also suffer from the high inference cost of LLMs. Some methods \cite{kang2025exploringpotentialllmsserendipity,yuan-etal-2025-solar} require LLMs to judge the serendipity of candidate items for each recommendation request, making real-time exploration over large-scale items impractical, as shown in Fig.~\ref{fig:methods}(a). Other methods \cite{10.1145/3664190.3672521} reduce online cost through nearline adaptation with periodic refresh, yet they still cannot support per-request real-time inference, as shown in  Fig.~\ref{fig:methods}(b). 
Consequently, existing methods remain bounded by candidate selection or refresh frequency, rather than enabling low-latency exploration over a large-scale item corpus.

\header{Proposed Methods}
To address the above limitations, we propose \textbf{RESELL}, a novel framework that improves sequential recommenders via \underline{\textbf{re}}inforced \underline{\textbf{se}}rendipitous guidance from \underline{\textbf{LL}}Ms. Specifically, RESELL contains the following training procedures. 

(1) \textit{Serendipitous Intent Reasoning} uses a teacher LLM to infer user-specific serendipitous intents given both the interaction history and the target serendipitous item, ensuring personalization of serendipity.
The output reasoning chain, excluding the target item information, serves as training data for the following student LLM. 

(2) \textit{Serendipitous Intent Distillation} trains a student LLM to infer the user's potential serendipitous intents given only the historical sequence without supervision of target items. The outputs are more generalizable serendipitous intents rather than specific items, thus alleviating the scarcity of explicit serendipitous supervision.

(3) \textit{Intent Alignment via Reinforcement Learning} further bridges the semantic gap between LLM generation and recommendation recall, reinforcing the distilled intents to be better aligned with recommendation utility.

(4) \textit{Serendipitous Intent-Guided Recommender Fine-Tuning} optimizes
a lightweight sequential recommender with the inferred serendipitous intents from the student LLM, enabling the sequential recommender to conduct serendipitous exploration while maintaining the exploitation of collaborative signals.

Besides, RESELL also uses an \emph{Intent-Enhanced Representation Learning} module to learn more semantically meaningful item representations, which is further utilized to perform item recall or compute serendipitous rewards.  

For model serving, only the fine-tuned lightweight sequential recommender is used to generate serendipitous recommendation, providing efficient services with low computational cost.

\header{Contributions} The main contributions of this work are:
\begin{itemize}[leftmargin=*] 
\item \textbf{RESELL: the first model-agnostic serendipity enhancement framework for sequential recommendation.} To the best of our knowledge, RESELL is the first model-agnostic framework that integrates serendipitous exploration from LLMs with the exploitation of collaborative signals via reinforced training. 

\item \textbf{Zero inference overhead.} RESELL strictly confines heavy LLM computations to the training stage, introducing no extra inference latency to the backbone recommender models.

\item \textbf{Broad applicability and effectiveness.} Extensive experiments on four datasets and four backbone sequential recommender models demonstrate that RESELL significantly enhances serendipity while maintaining or even improving overall performance.
\end{itemize}

%% file: sections/related_works.tex
\section{Related Works}
In this section, we provide a literature review regarding sequential recommendation and serendipity recommendation.
\subsection{Sequential Recommendation}
Sequential recommendation (SR) aims to predict the next item based on users' historical behavior sequences. Early methods employ Markov Chains (MCs) to capture local transition patterns, e.g., FPMC~\cite{10.1145/1772690.1772773}. 
With the advance of deep learning, RNN-based approaches like GRU4Rec~\cite{hidasi2016sessionbasedrecommendationsrecurrentneural} and CNN-based methods like Caser~\cite{tang2018personalizedtopnsequentialrecommendation} have been proposed. Besides, self-attention mechanisms have shown strong capabilities to improve SR, e.g., SASRec~\cite{kang2018selfattentivesequentialrecommendation} uses unidirectional Transformers, while BERT4Rec~\cite{sun2019bert4recsequentialrecommendationbidirectional} adopts bidirectional context modeling. 
SR-GNN~\cite{Wu_2019} further models sequences as graphs via graph neural networks. 
To address data sparsity, self-supervised learning approaches have emerged, including S$^3$-Rec \cite{Zhou_2020}, CL4SRec \cite{xie2021contrastivelearningsequentialrecommendation}, and DuoRec \cite{Qiu_2022}, which leverage contrastive learning and data augmentation for robust representation learning.
More recently, some studies have explored the use of LLMs for SR, e.g., using LLMs as encoders to generate auxiliary features\cite{chen2024hllmenhancingsequentialrecommendations,liu2024llmemblargelanguagemodel,qu2024elephantroomrethinkingusage}, or using LLMs directly as the  recommenders\cite{cao2024genrecgenerativesequentialrecommendation, Bao_2023, Li2024CALRecCA}.

\subsection{Serendipity Recommendation}
The core objective of serendipity recommendation is to provide unexpected yet relevant items to break the filter bubble \cite{Matt2014EscapingFT,10.1145/3308558.3313469}. 
Conventional approaches typically fall into three paradigms \cite{10.1145/3605145}: 
pre-processing methods reshape training data distribution through graph-based random walks~\cite{Onuma2009TANGENTAN} or augmented sampling~\cite{10.5555/3367243.3367420}; 
in-processing approaches optimize model architectures to balance relevance and serendipity, such as PURS~\cite{li2021purspersonalizedunexpectedrecommender}, SerenEnhance~\cite{10.1145/3539618.3591787}, and DESR~\cite{10.1016/j.eswa.2021.115660}; 
and post-processing methods refine recommender outputs via heuristic re-ranking algorithms like MMR~\cite{10.1145/3130348.3130369} and Auralist~\cite{Zhang2012AuralistIS}. 
Recent studies have explored LLMs for serendipity recommendation. 
One line of work uses LLMs as judges or post-hoc rerankers over candidate items. 
For example, SOLAR~\cite{yuan-etal-2025-solar} uses LLMs as rerankers to rank candidate items by serendipity, while ~\cite{10.1145/3664190.3672521} and  ~\cite{Tokutake_2024, Tokutake_2025} use LLMs as judges to assess whether an item is serendipitous. 
Another line of work employs LLMs to periodically generate serendipitous items, which are then fused with collaboratively retrieved candidates for downstream reranking, as explored by SerenGPT~\cite{xi2025burstingfilterbubbleenhancing}.


Despite these advances, existing LLM-based serendipity recommendation methods still suffer from two critical bottlenecks: prohibitive online inference latency and detachment from collaborative signals. 
To address these challenges, we propose RESELL, a model-agnostic framework that 
decouples LLM inference from recommender models while introducing reinforced serendipitous guidance into collaborative sequential recommenders.

%% file: sections/preliminaries.tex
\section{Preliminaries}
In this section, we provide prelinaries of this work, including task formulation and serendipity definition.
\subsection{Task Formulation}

Let $\mathcal{U}$ and $\mathcal{V}$ denote the user set and item set. For each user $u \in \mathcal{U}$, the historical interaction sequence is $\mathcal{H}_u = \{v_1^{(u)}, v_2^{(u)}, \dots, v_t^{(u)}\}$, where $v_k^{(u)} \in \mathcal{V}$ denotes the interacted item at step $k$. The task of SR is usually defined as next-item prediction, where a function $f_{\theta}$ is learned to predict the probability of $v_{t+1}^{(u)}$ based on $\mathcal{H}_u$.

In this work, we define \textbf{Serendipity-Aware Sequential Recommendation} as a joint optimization task that balances recommendation accuracy and serendipity exploration. Formally, the objective of model training is defined as seeking $\theta^*$ that satisfies:
\begin{equation}
\theta^* = \mathop{\arg\max}_{\theta} \sum_{u \in \mathcal{U}} \Big( \mathcal{M}_{acc}(v_{t+1}^{(u)}, R_u) + \mathcal{M}_{sere}(R_u, \mathcal{H}_u) \Big),
\end{equation}
where \(R_u\) denotes the recommendation list generated by \(f_{\theta}\) for user \(u\), \(\mathcal{M}_{acc}\) measures recommendation accuracy with respect to the ground-truth item \(v_{t+1}^{(u)}\), and \(\mathcal{M}_{sere}\) evaluates the serendipity of \(R_u\) conditioned on the historical sequence \(\mathcal{H}_u\).
\subsection{Definition of Serendipity}

Defining serendipity from a user-centric perspective based on subjective emotional feedback (e.g., user surveys\cite{10.1145/3167132.3167276} or emotional reviews\cite{10.1145/3539618.3591787}) is inherently limited, as such criteria vary significantly across individuals, hindering the construction of a scalable benchmark.
To overcome this limitation, following the standard offline serendipity evaluation practice of using semantic distance as a proxy for unexpectedness~\cite{10.1145/2559952,10.1016/j.knosys.2016.08.014,10.1145/2926720}, we adopt an objective, system-centric perspective and characterize serendipity as a distributional shift in the semantic space. Under this formulation, serendipitous interactions correspond to authentic user behaviors that deviate substantially from their historical preferences, thereby indicating a breakthrough beyond the filter bubble.


To formally define serendipitous interactions, we quantify the deviation of a target item from a user's established interests. Given a user $u$ and the historical interaction sequence $\mathcal{H}_{u}$, we formulate the \textbf{Maximum Historical Proximity} of a target item $v_{tgt}$ as its homogeneity score:
\begin{equation}
    \text{score}_{prox}(v_{tgt}, \mathcal{H}_{u}) = \max_{v_i \in \mathcal{H}_{u}} \text{sim}(\mathbf{e}_{v_{tgt}}, \mathbf{e}_{v_i}),
\end{equation}
where $\mathbf{e}_{(\cdot)}$denotes the dense item representation obtained by encoding the item's title and category via a semantic encoder model, and $\text{sim}(\cdot, \cdot)$ is the cosine similarity. A critically low proximity score implies that $v_{tgt}$ exhibits a significant semantic gap from the user's historical interest cluster.

To ensure rigorous evaluation and prevent data leakage, we establish a global homogeneity threshold $\tau$ strictly based on the tail 20\% of proximity scores within the training set $\mathcal{D}_{train}$. The serendipitous interaction set $\mathcal{D}_{sere}$ is formally defined as the collection of interactions that significantly deviate from historical user interests:
\begin{equation}
\label{eq:filter}
    \mathcal{D}_{sere} = \left\{ (u, v_{tgt}) \mid \text{score}_{prox}(v_{tgt}, \mathcal{H}_{u}) \le \tau \right\}.
\end{equation}

%% file: sections/method.tex
\section{The Proposed RESELL Framework}

\begin{figure*}
    \centering
    \includegraphics[width=1.0\textwidth]{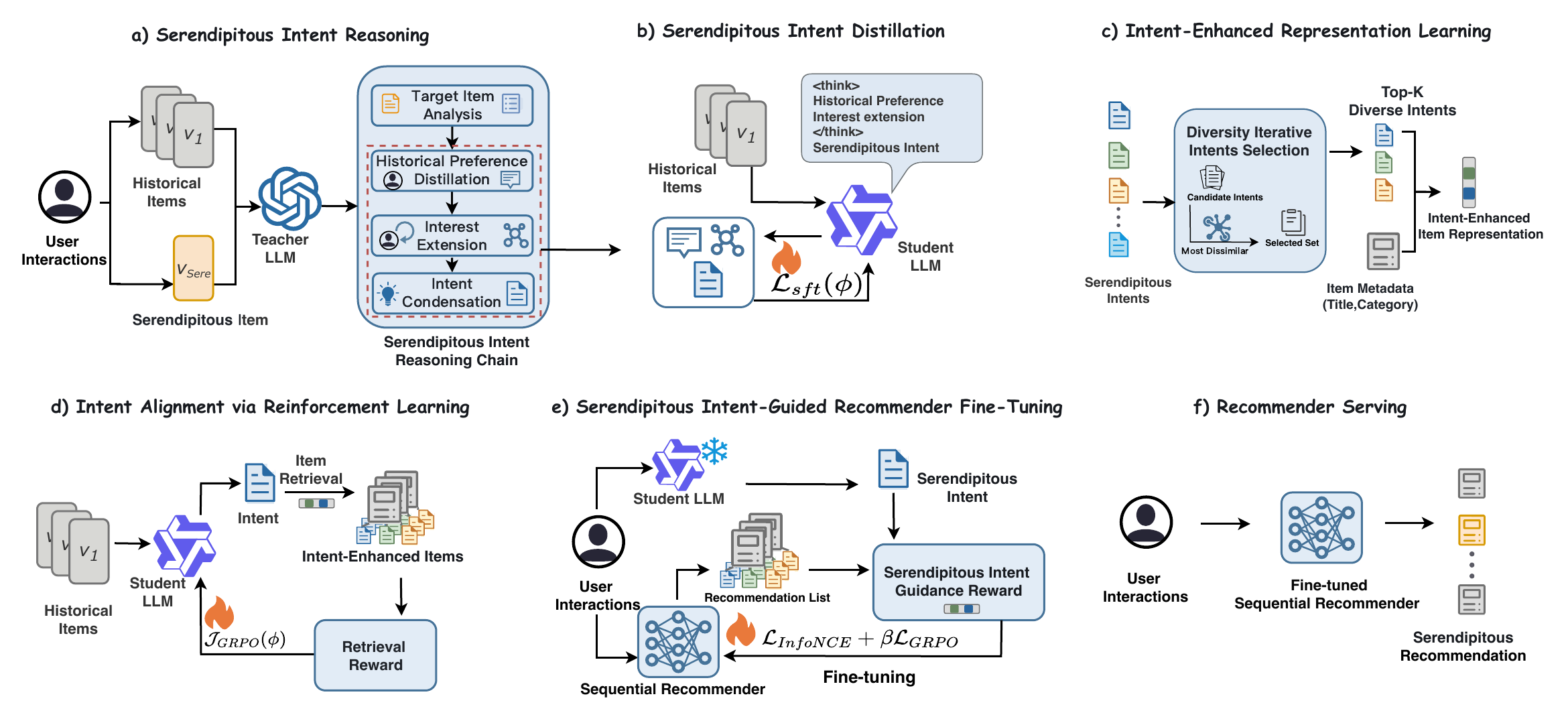} 
    \caption{Overview of \textbf{RESELL}. The training stage includes four main procedures: (a) Serendipitous Intent Reasoning, which uses a teacher LLM to infer user-specific serendipitous intents; (b) Serendipitous Intent Distillation, which trains a student LLM to infer potential serendipitous intents from user history ; (d) Intent Alignment via Reinforcement Learning, which aligns the distilled intents with recommendation utility; and (e) Serendipitous Intent-Guided Recommender Fine-Tuning, which optimizes the sequential recommender for serendipitous exploration while preserving collaborative exploitation. In addition, (c) Intent-Enhanced Representation Learning is used to learn semantically meaningful item representations for item recall and computing serendipitous reward. In the (f) Recommender Serving stage, only the trained recommender is used for inference.}
    \label{framework}

\end{figure*}
As illustrated in Fig.~\ref{framework}, RESELL consists of  \emph{Serendipitous Intent Reasoning}, \emph{Serendipitous Intent Distillation}, \emph{Intent Alignment via Reinforcement Learning}, \emph{Serendipitous Intent-Guided Recommender Fine-Tuning}, together with an \emph{Intent-Enhanced Representation Learning} module. 
In this section, we describe each module in detail.

\subsection{Serendipitous Intent Reasoning}

\begin{figure}[htbp]
    \centering
    \includegraphics[width=0.9\columnwidth,]{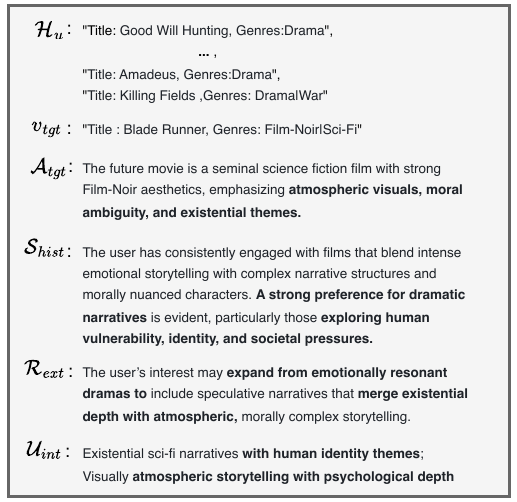} 
    \caption{An illustration of \emph{Serendipitous Intent Reasoning}.}
    \label{fig:outputdetail}
\end{figure}

To bridge the gap between users' narrow interests and serendipitous items, we use LLMs to reason and explicitly summarize the latent intent underlying a user's acceptance of serendipitous items within historical interactions.
Formally, given a user's historical interaction sequence $\mathcal{H}_u \in \mathcal{D}_{sere}$ and the next serendipitous item $v_{tgt}$, the goal is to generate structured intent reasoning $\mathcal{I}_{sere}$ using a strong teacher LLM with large-scale parameters. 
This is modeled as a prompt-based conditional text generation task:
\begin{equation}
    \mathcal{I}_{sere} = \mathop{\arg\max}_{Y} P_T(Y \mid \mathcal{H}_u, v_{tgt}, \mathcal{P}),
\end{equation}
where $\mathcal{P}$ is a pre-defined multi-step instruction template. $P_T$ denotes the generation probability of the teacher LLM.

To mitigate the hallucination problem of LLMs in complex reasoning and improve the logical rigor, we decouple the generation of $\mathcal{I}_{sere}$ into four structured stages, i.e., $\mathcal{I}_{sere} = \langle \mathcal{A}_{tgt}, \mathcal{S}_{hist}, \mathcal{R}_{ext}, \mathcal{U}_{int} \rangle$. 
Fig.~\ref{fig:outputdetail} gives an illustration of the four reasoning elements. 
\begin{itemize}[leftmargin=*]
    \item \textbf{Target Item Analysis ($\mathcal{A}_{tgt}$):} $\mathcal{A}_{tgt}$ aims to analyze the potential interest points of $v_{tgt}$ that may attract the user (e.g., fine-grained categories, stylistic features, and core utilities).
    \item \textbf{Historical Preference Distillation ($\mathcal{S}_{hist}$):} Based on the user's historical interaction sequence $\mathcal{H}_u$, the LLM systematically induces and abstracts the user's past interests, summarizing their stable interest features exhibited over a relatively long time span to form a unified long-term interest description $\mathcal{S}_{hist}$.
    \item \textbf{Interest Extension ($\mathcal{R}_{ext}$):} This stage forms the core cognitive leap of serendipity. Given $\mathcal{S}_{hist}$ and $\mathcal{A}_{tgt}$, it builds a logical extension from the user's existing preferences to the novel interests of the serendipitous item. The LLM is constrained to show how known preferences are reasonably generalized to the target item, thereby helping the user move beyond existing interest boundaries while preserving relevance.
    \item \textbf{Intent Condensation ($\mathcal{U}_{int}$):} Based on the analysis chain of above steps, the teacher LLM finally outputs a condensed serendipitous intent $\mathcal{U}_{int}$ of the user towards the serendipitous item, capturing underlying reasons why the serendipitous item is appealing in light of the user's existing interests.
\end{itemize}

\subsection{Serendipitous Intent Distillation}
Although the teacher LLM can infer high-quality serendipitous intents from observed user interactions, it involves the supervision of the target item $v_{tgt}$. However, $v_{tgt}$ is unknown for inference. 
To address the above problem, we propose an intent distillation module that trains a student LLM $\mathcal{M}_{\phi}$ to infer users' potential serendipitous intents only from the historical interaction sequence $\mathcal{H}_u$.


Inspired by prior studies showing that rationale supervision improves model reasoning and generalization \cite{wei2023chainofthoughtpromptingelicitsreasoning,hsieh2023distillingstepbystepoutperforminglarger}, we train $\mathcal{M}_{\phi}$ to learn both the reasoning trajectory and the final intent. 
Specifically, we concatenate the historical preference distillation $\mathcal{S}_{hist}$ and the interest extension $\mathcal{R}_{ext}$ produced by the teacher LLM, and define them as the explicit reasoning process, denoted by $Y_{rat} = [\mathcal{S}_{hist} \oplus \mathcal{R}_{ext}]$. 
The final condensed serendipitous intent $\mathcal{U}_{int}$ is defined as the reasoning result, denoted by $Y_{res} = [\mathcal{U}_{int}]$. 
For each training instance obtained from $\mathcal{D}_{sere}$, the input to $\mathcal{M}_{\phi}$ is only $\mathcal{H}_u$, while the target output sequence is the concatenation $Y = [Y_{rat} \oplus Y_{res}]$.
The training objective is then defined as:
\begin{equation}
\mathcal{L}_{sft}(\phi) = - \mathbb{E}_{(\mathcal{H}_u, Y)} \left[ \sum_{t=1}^{|Y|} \log P_{\phi}(y_t \mid \mathcal{H}_u, y_{<t}) \right],
\end{equation}
where $y_t$ denotes the $t$-th token in $Y$, and $y_{<t}$ denotes its preceding context. $P_{\phi}$ is the generation probability of the student LLM.
This objective trains $\mathcal{M}_{\phi}$ to model the joint conditional probability of the reasoning process and the final intent, which is denoted as $P(Y_{rat}, Y_{res} \mid \mathcal{H}_u)$, thereby encouraging rational intent inference through explicit intermediate reasoning.

\subsection{Intent-Enhanced  Representation Learning}
Serendipity is highly subjective and context-dependent, rather than an intrinsic item feature. The same item might surprise different users for entirely different reasons (e.g., aesthetic novelty vs. functional complementarity). 
To better support item retrieval and serendipitous reward modeling, we improve item representation learning with serendipitous intents generated by the teacher LLM. 

Specifically, for each serendipitous item $v_{tgt}$, we collect all intents inferred by the teacher LLM from different $\mathcal{H}_u$ to construct an intent candidate pool \(\mathcal{U}_{{\mathrm{cand}}} = \{\mathcal{U}_{\mathrm{int}}^1, \mathcal{U}_{\mathrm{int}}^2, \dots, \mathcal{U}_{\mathrm{int}}^n\}\). We then propose \textbf{Diversity Iterative Intents Selection}, a heuristic greedy sampling strategy, to select a compact yet informative top-\(K\) subset of intents from $\mathcal{U}_{\mathrm{cand}}$, which serves as the intent description to enhance the item representation learning. 

We first choose an anchor intent that is closest to the semantic centroid of the candidate pool $\mathcal{U}_{\mathrm{cand}}$, thereby capturing the most representative serendipitous characteristic of the item. 
The anchor intent is then put into a selection set of intents $\mathcal{U}_{{\mathrm{sel}}}$.
The remaining intents are then selected iteratively to maximize intent diversity. 
At each step, we choose the intent with the minimum semantic similarity to the selected set:
\begin{equation}
\mathcal{U}_{\mathrm{int}}^*
=
\mathop{\arg\min}_{\mathcal{U}_{\mathrm{int}}^i \in \mathcal{U}_{{\mathrm{cand}}} \setminus \mathcal{U}_{{\mathrm{sel}}}}
\left(
\max_{\mathcal{U}_{\mathrm{int}}^j \in \mathcal{U}_{{\mathrm{sel}}}}
\mathrm{sim}\!\left(\mathcal{U}_{\mathrm{int}}^{i}, \mathcal{U}_{\mathrm{int}}^{j}\right)
\right).
\end{equation}
Then $\mathcal{U}_{\mathrm{int}}^*$ is inserted into $\mathcal{U}_{{\mathrm{sel}}}$ until \(|\mathcal{U}_{{\mathrm{sel}}}| = K\). 
The resulting intent set \(\mathcal{U}_{{\mathrm{sel}}}\)  summarizes the aggregation of diverse intents which can be inferred from the item $v_{tgt}$.

Then \(\mathcal{U}_{{\mathrm{sel}}}\) is concatenated with the item's intrinsic metadata, including title, category, etc, to formulate a final description of the item. 
The above description is then encoded by a semantic encoder, e.g., a language model encoder $f_{enc}$, to obtain an intent-enhanced item representation \(\mathbf{e}'_{v_{tgt}}\), which is further utilized to recall items or compute the serendipitous reward. 
In this way, both item retrieval and serendipitous reward modeling can benefit from item metadata and diverse serendipitous signals.
\subsection{Intent Alignment via RL}
While \emph{Serendipitous Intent Distillation}  equips the student LLM with basic intent reasoning capability, it focuses on optimizing token-level likelihood and does not explicitly align with item recommendation utility.  
To bridge the gap between language generation and item recall, we further optimize the student LLM through reinforcement learning (RL) with retrieval-based rewards.

In the intent alignment RL settings, the state is defined as the user's historical interaction sequence \( s=\mathcal{H}_u \), while the action sampled from policy \( \pi_{\phi} \) corresponds to the generated trajectory \( a=[\hat{Y}_{\text{rat}} \oplus \hat{Y}_{\text{res}}] \). The reward is defined based on the item retrieval accuracy induced by the generated intent.
In other words, $\hat{Y}_{\text{res}}$ is used to retrieve items, and the reward is calculated based on the retrieval performance.

Specifically, the predicted intent \( \hat{\mathcal{U}}_{\text{int}} \) is extracted from \( a \) and encoded by the encoder model \(f_{\text{enc}}\) into \( \mathbf{e}_{\text{int}}\).The similarity between \( \mathbf{e}_{\text{int}} \) and intent-enhanced item representation \( \mathbf{e}'_{v} \) is computed as
\( \text{score}(v)=cosine<\mathbf{e}_{int},\mathbf{e}'_{v}>\).
Then all candidate items \( v \in \mathcal{V} \) are ranked to form a ranked list \( l_{{rank}}\) based on $\text{score}(v)$.
The reward is then defined as:

\begin{equation} r(a)=\text{NDCG}(l_{{rank}}, v_{{tgt}}). \label{reward student model} \end{equation}
After obtaining the rewards, we use the standard GRPO algorithm to compute the loss $\mathcal{J}_{\text{GRPO}}(\phi)$ for gradient-based parameter updates. In this way, the student LLM is reinforced to generate serendipitous intents that can better serve the item recommendation task.

\subsection{Intent-Guided Recommender Fine-Tuning}
To jointly conduct serendipitous exploration and collaborative exploitation in a unified framework, we seamlessly introduce serendipitous guided RL into the contrastive training of the recommender, enabling the recommender to proactively evolve towards serendipitous intents while maintaining overall recommendation accuracy.

The state $s=\mathcal{H}_u$ denotes the user's historical interaction sequence, and the action $a=v$ corresponds to the item selected under the policy $\pi_{\theta}$.
In standard GRPO for LLMs, exploration is typically achieved by sampling multiple outputs from the full vocabulary distribution during auto-regressive generation. 
However, given the large volume of candidate items, sampling over all items is computationally expensive. 
To conduct efficient group sampling, we restrict the sampling candidates to a truncated set of items within the current training batch. 
Specifically, in each group sampling step, the action space is limited to the top-\(M\) items with the highest predicted probabilities within the current training batch \(\mathcal{B}\), denoted as \(\mathcal{G} = \{v_1, v_2, \dots, v_M\}\).



Then we define the \textbf{Serendipitous Intent Guidance Reward} according to the semantic similarity between the inferred serendipitous intents from the student LLM  and action representations.
Specifically, the frozen student model $\mathcal{M}_{\phi}$ infers the user's structured serendipitous intent $\mathcal{U}_{\text{int}}$ from state $s$, which is then encoded by \(f_{\text{enc}}\) into the intent vector $\mathbf{e}_{\text{int}}$. For each item $v_i \in \mathcal{G}$, the reward is defined as the cosine similarity between $\mathbf{e}_{\text{int}}$ and the intent-enhanced item representation $\mathbf{e}'_{v_i}$, i.e., 
$r_{vi} = cosine<\mathbf{e}_{\text{int}},\mathbf{e}'_{v_i}>$.
The normalized advantage is then computed as $\hat{A}_i = (r_{vi} - \mu_g) / \sigma_g$, where $\mu_g$ denotes the mean while $\sigma_g$ denotes the standard deviation computed upon group $\mathcal{G}$.
Then the policy $\pi_{\theta}$ is optimized with the GRPO objective:
\begin{equation}
\label{eq:func_GRPO}
    \mathcal{L}_{\text{GRPO}}(\theta) = - \mathbb{E}\Bigg[ \frac{1}{M} \sum_{i=1}^M \left( \frac{\pi_{\theta}(v_i \mid s)}{\pi_{\theta_{\text{old}}}(v_i \mid s)} \hat{A}_i \right) \Bigg].
\end{equation}
Here, $\pi_{\theta}(v_i \mid s)$ denotes the policy probability of item $v_i$ under state $s$, with normalization performed over the items within the training batch $\mathcal{B}$ rather than the whole item space. 

To incorporate the serendipity signal while retaining collaborative relevance, we jointly optimize the in-batch InfoNCE loss $\mathcal{L}_{\text{InfoNCE}}$ \cite{Zhou_2020,xie2021contrastivelearningsequentialrecommendation,Qiu_2022} and the GRPO-based RL objective. The final training objective is defined as
\begin{equation}
\label{eq:RESELL_LOSS}
    \mathcal{L}(\theta) = \mathcal{L}_{InfoNCE}(\theta) + \beta \mathcal{L}_{GRPO}(\theta),
\end{equation}
where $\beta$ is a hyperparameter that controls the trade-off between recommendation accuracy and serendipity. 





\subsection{Recommender Serving}
Through the above training stages, the sequential recommender is reinforced to produce serendipitous recommendation under the guidance of serendipitous intents. 
During inference, only the fine-tuned sequential recommender is retained, enabling it to generate serendipitous recommendation without requiring any LLM participation or introducing additional computational cost.

%% file: sections/experienments.tex
\section{Experiments}
In this section, we conduct experiments to verify the effectiveness of RESELL. We aim to answer the following research questions:

\header{RQ1} How does RESELL perform compared with existing serendipity recommendation methods?

\header{RQ2} How do the components and key hyperparameters of RESELL affect the recommendation performance?

\header{RQ3} How does RESELL generate serendipity recommendation?

\header{RQ4} Why is RESELL effective in preserving established interests
while enhancing serendipitous recommendation?

\begin{table}[htbp]
  \centering
  \caption{Statistics of the datasets.}
  \label{tab:dataset}
  \begin{tabular}{lrrrrr}
    \toprule
    Datasets & \#Users & \#Items & \#Inters  & Sparsity \\
    \midrule
    ML-1M    & 6,030   & 3,370   & 895,048    & 95.60\%  \\
    Sports   & 35,598  & 18,357  & 260,739       & 99.96\%  \\
    Toys     & 19,412  & 11,924  & 148,185       & 99.94\%  \\
    $\text{SerenLens}_\text{Book}$  & 2,346& 113,876  & 262,691       & 99.90\%  \\
    \bottomrule
  \end{tabular}
\end{table}
\subsection{Experimental Settings}
\subsubsection{Datasets}
This work utilizes four datasets: the Sports and Toys datasets, which correspond to the ``Sports and Outdoors'' and ``Toys and Games'' categories of the Amazon review dataset \cite{He_2016}, respectively, the ML-1M dataset, which contains movie rating data \cite{10.1145/2827872}, and $\text{SerenLens}_\text{Book}$, a serendipity-annotated dataset constructed from Amazon Book reviews via crowd-sourced labeling\cite{10.1145/3539618.3591787}.
Following the common preprocessing practice in existing studies \cite{he2020lightgcnsimplifyingpoweringgraph,xie2021contrastivelearningsequentialrecommendation}, we filter out users and items with fewer than 5 interactions. 
For dataset splitting, we adopt the \emph{Global Temporal Split} strategy referenced in \cite{Gusak_2025}, partitioning the interaction records into training, validation, and test sets at a ratio of 8:1:1. 
Detailed statistics of the datasets are summarized in Table~\ref{tab:dataset}.

\subsubsection{Baselines} We include two kinds of baselines, one serves as the backbone sequential recommenders, and the other is used for serendipity recommendation comparison.

\header{Backbone sequential recommenders} We implement RESELL with four representative sequential recommendation models, including \textbf{SASRec} \cite{kang2018selfattentivesequentialrecommendation}, \textbf{LightSANs} \cite{10.1145/3404835.3462978}, \textbf{TTT4Rec} \cite{yang2024ttt4rectesttimetrainingapproach}, and \textbf{Mamba4Rec} \cite{liu2024mamba4recefficientsequentialrecommendation}, to verify the generalization capability of our methods. 

\header{Serendipity recommendation baselines} 
We compare our method with two SOTA serendipity recommendation models, \textbf{PURS} \cite{li2021purspersonalizedunexpectedrecommender} and \textbf{SerenEnhance} \cite{10.1145/3539618.3591787}. Specifically, PURS enhances GRU-based recommendation by explicitly modeling unexpectedness, while SerenEnhance jointly models relevance and unexpectedness through self-enhanced preference learning.
 We exclude recent LLM-based serendipity methods that either use candidate reranking, with prohibitive latency for full-corpus recommendation and no recall gain \cite{10.1145/3664190.3672521,yuan-etal-2025-solar}, or optimize serendipity without preserving preference continuity \cite{xi2025burstingfilterbubbleenhancing}.
\begin{table*}[t]
\centering
\caption{Performance comparison on four datasets and four backbone sequential recommenders. The best and second-best results are highlighted in \textbf{bold} and \underline{underlined}, respectively. ``Improv.'' denotes the relative gain of RESELL over the Base model, with \textcolor{emphasisred}{red values} indicating positive gains.}
\label{tab:overall_performance}
\resizebox{\textwidth}{!}{
\begin{tabular}{c c c c c ccc ccc ccc ccc}
\toprule
\multirow{2}{*}{Datasets} & \multicolumn{2}{c}{\multirow{2}{*}{Metric}} & \multirow{2}{*}{PURS} & \multirow{2}{*}{SerenEnhance} & \multicolumn{3}{c}{SASRec} & \multicolumn{3}{c}{LightSANs} & \multicolumn{3}{c}{TTT4Rec} & \multicolumn{3}{c}{Mamba4Rec} \\
\cmidrule(lr){6-8} \cmidrule(lr){9-11} \cmidrule(lr){12-14} \cmidrule(lr){15-17}
& \multicolumn{2}{c}{} & & & Base & RESELL & Improv. & Base & RESELL & Improv. & Base & RESELL & Improv. & Base & RESELL & Improv. \\
\midrule

\multirow{12}{*}{ML-1M} 
& \multirow{4}{*}{Overall} 
  & $\text{Recall}@5$    & 0.0900 & 0.0767 & 0.1438 & 0.1507 & \textcolor{emphasisred}{4.80\%} & 0.1452 & 0.1515 & \textcolor{emphasisred}{4.34\%} & 0.1452 & 0.1494 & \textcolor{emphasisred}{2.90\%} & \underline{0.1512} & \textbf{0.1568} & \textcolor{emphasisred}{3.71\%} \\
& &$\text{Recall}@100$  & 0.5540 & 0.5419 & 0.6781 & \textbf{0.6891} & \textcolor{emphasisred}{1.63\%} & 0.6582 & 0.6643 & \textcolor{emphasisred}{0.93\%} & 0.6758 & 0.6789 & \textcolor{emphasisred}{0.46\%} & 0.6799 & \underline{0.6878} & \textcolor{emphasisred}{1.17\%} \\
& & $\text{NDCG}@5$     & 0.0559 & 0.0460 & 0.0913 & 0.0961 & \textcolor{emphasisred}{5.26\%} & 0.0951 & 0.0998 & \textcolor{emphasisred}{4.95\%} & 0.0922 & 0.0951 & \textcolor{emphasisred}{3.15\%} & \underline{0.0962} & \textbf{0.1002} & \textcolor{emphasisred}{4.16\%} \\
& & $\text{NDCG}@100$  & 0.1561 & 0.1457 & 0.2097 & \underline{0.2157} & \textcolor{emphasisred}{2.87\%} & 0.2082 & 0.2129 & \textcolor{emphasisred}{2.26\%} & 0.2097 & 0.2123 & \textcolor{emphasisred}{1.24\%} & 0.2133 & \textbf{0.2183} & \textcolor{emphasisred}{2.35\%} \\
\cmidrule{2-17}
& \multirow{4}{*}{Serendipity} 
  & $\text{Recall}_{s}@5$  & 0.0521 & 0.0410 & 0.0839 & \underline{0.0960} & \textcolor{emphasisred}{14.43\%} & 0.0846 & 0.0922 & \textcolor{emphasisred}{8.99\%} & 0.0805 & 0.0935 & \textcolor{emphasisred}{16.15\%} & 0.0904 & \textbf{0.1012} & \textcolor{emphasisred}{11.95\%} \\
& & $\text{Recall}_{s}@100$ & 0.3668 & 0.3529 & 0.4868 & \underline{0.5109} & \textcolor{emphasisred}{4.96\%}  & 0.4641 & 0.4805 & \textcolor{emphasisred}{3.54\%} & 0.4854 & 0.4982 & \textcolor{emphasisred}{2.64\%}  & 0.4924 & \textbf{0.5145} & \textcolor{emphasisred}{4.49\%} \\
& & $\text{NDCG}_{s}@5$  & 0.0490 & 0.0231 & 0.0518 & \underline{0.0604} & \textcolor{emphasisred}{16.61\%} & 0.0544 & 0.0597 & \textcolor{emphasisred}{9.75\%} & 0.0499 & 0.0585 & \textcolor{emphasisred}{17.24\%} & 0.0563 & \textbf{0.0643} & \textcolor{emphasisred}{14.21\%} \\
& & $\text{NDCG}_{s}@100$ & 0.0984 & 0.0888 & 0.1390 & \underline{0.1509} & \textcolor{emphasisred}{8.57\%}  & 0.1368 & 0.1438 & \textcolor{emphasisred}{5.12\%} & 0.1379 & 0.1466 & \textcolor{emphasisred}{6.31\%}  & 0.1439 & \textbf{0.1545} & \textcolor{emphasisred}{7.37\%} \\
\cmidrule{2-17}
& \multirow{4}{*}{Naive} 
  & $\text{Recall}_{n}@5$   & 0.1000 & 0.0862 & 0.1595 & 0.1650 & \textcolor{emphasisred}{3.45\%} & 0.1612 & 0.1671 & \textcolor{emphasisred}{3.67\%} & 0.1622 & 0.1640 & \textcolor{emphasisred}{1.11\%} & \underline{0.1680} & \textbf{0.1713} & \textcolor{emphasisred}{1.97\%} \\
& & $\text{Recall}_{n}@100$ & 0.1715 & 0.5921 & 0.7284 & \textbf{0.7360} & \textcolor{emphasisred}{1.05\%} & 0.7092 & 0.7387 & \textcolor{emphasisred}{4.16\%} & 0.7257 & 0.7264 & \textcolor{emphasisred}{0.10\%} & 0.7309 & \underline{0.7333} & \textcolor{emphasisred}{0.33\%} \\
& & $\text{NDCG}_{n}@5$  & 0.0623 & 0.0521 & 0.1016 & 0.1054 & \textcolor{emphasisred}{3.75\%} & 0.1059 & 0.1064 & \textcolor{emphasisred}{0.47\%} & 0.1033 & 0.1047 & \textcolor{emphasisred}{1.36\%} & \underline{0.1071} & \textbf{0.1096} & \textcolor{emphasisred}{2.34\%} \\
& & $\text{NDCG}_{n}@100$ & 0.0852 & 0.1608 & 0.2282 & \underline{0.2328} & \textcolor{emphasisred}{2.02\%} & 0.2269 & 0.2310 & \textcolor{emphasisred}{1.81\%} & 0.2285 & 0.2295 & \textcolor{emphasisred}{0.44\%} & 0.2322 & \textbf{0.2351} & \textcolor{emphasisred}{1.25\%} \\
\midrule

\multirow{12}{*}{Sports} 
& \multirow{4}{*}{Overall} 
  & $\text{Recall}@5$    & 0.0033 & 0.0015 & 0.0218 & \textbf{0.0232} & \textcolor{emphasisred}{6.43\%} & 0.0184 & 0.0201 & \textcolor{emphasisred}{9.24\%} & 0.0215 & \underline{0.0228} & \textcolor{emphasisred}{6.05\%} & 0.0197 & 0.0203 & \textcolor{emphasisred}{3.05\%} \\
& & $\text{Recall}@100$ & 0.0373 & 0.0197 & \underline{0.1288} & \textbf{0.1312} & \textcolor{emphasisred}{1.87\%} & 0.0768 & 0.0826 & \textcolor{emphasisred}{7.56\%} & 0.1229 & 0.1264 & \textcolor{emphasisred}{2.85\%} & 0.1209 & 0.1234 & \textcolor{emphasisred}{2.07\%} \\
& & $\text{NDCG}@5$   & 0.0021 & 0.0009 & 0.0118 & \underline{0.0125} & \textcolor{emphasisred}{5.94\%} & 0.0139 & \textbf{0.0151} & \textcolor{emphasisred}{8.64\%} & 0.0118 & 0.0123 & \textcolor{emphasisred}{4.24\%} & 0.0106 & 0.0110 & \textcolor{emphasisred}{3.77\%} \\
& & $\text{NDCG}@100$   & 0.0089 & 0.0044 & 0.0341 & \textbf{0.0351} & \textcolor{emphasisred}{2.94\%} & 0.0261 & 0.0280 & \textcolor{emphasisred}{7.28\%} & 0.0328 & 0.0339 & \textcolor{emphasisred}{3.36\%} & 0.0314 & 0.0324 & \textcolor{emphasisred}{3.18\%} \\
\cmidrule{2-17}
& \multirow{4}{*}{Serendipity} 
  & $\text{Recall}_{s}@5$   & 0.0007 & \underline{0.0036} & 0.0020 & 0.0027 & \textcolor{emphasisred}{35.00\%} & 0.0009 & 0.0009 & $-$ & 0.0020 & 0.0023 & \textcolor{emphasisred}{15.00\%} & 0.0029 & \textbf{0.0038} & \textcolor{emphasisred}{31.03\%} \\
& & $\text{Recall}_{s}@100$ & 0.0111 & 0.0269 & 0.0296 & 0.0341 & \textcolor{emphasisred}{15.21\%} & 0.0185 & 0.0206 & \textcolor{emphasisred}{11.36\%} & 0.0303 & 0.0330 & \textcolor{emphasisred}{8.92\%} & \underline{0.0350} & \textbf{0.0366} & \textcolor{emphasisred}{4.57\%} \\
& & $\text{NDCG}_{s}@5$  & 0.0006 & \underline{0.0019} & 0.0009 & 0.0013 & \textcolor{emphasisred}{44.45\%} & 0.0005 & 0.0005 & $-$ & 0.0011 & 0.0012 & \textcolor{emphasisred}{9.10\%} & 0.0014 & \textbf{0.0020} & \textcolor{emphasisred}{42.86\%} \\
& & $\text{NDCG}_{s}@100$ & 0.0026 & 0.0066 & 0.0064 & 0.0074 & \textcolor{emphasisred}{15.63\%} & 0.0042 & 0.0046 & \textcolor{emphasisred}{9.53\%} & 0.0065 & 0.0072 & \textcolor{emphasisred}{10.77\%} & \underline{0.0081} & \textbf{0.0086} & \textcolor{emphasisred}{6.18\%} \\
\cmidrule{2-17}
& \multirow{4}{*}{Naive} 
  & $\text{Recall}_{n}@5$    & 0.0038 & 0.0012 & 0.0254 & \textbf{0.0270} & \textcolor{emphasisred}{6.30\%} & 0.0216 & 0.0236 & \textcolor{emphasisred}{9.26\%} & 0.0250 & \underline{0.0266} & \textcolor{emphasisred}{6.40\%} & 0.0228 & 0.0233 & \textcolor{emphasisred}{2.19\%} \\
& & $\text{Recall}_{n}@100$ & 0.0421 & 0.0184 & \underline{0.1470} & \textbf{0.1490} & \textcolor{emphasisred}{1.37\%} & 0.0875 & 0.0940 & \textcolor{emphasisred}{7.43\%} & 0.1398 & 0.1435 & \textcolor{emphasisred}{2.65\%} & 0.1366 & 0.1393 & \textcolor{emphasisred}{1.98\%} \\
& & $\text{NDCG}_{n}@5$  & 0.0024 & 0.0007 & 0.0138 & 0.0145 & \textcolor{emphasisred}{5.08\%} & \underline{0.0164} & \textbf{0.0177} & \textcolor{emphasisred}{7.93\%} & 0.0138 & 0.0144 & \textcolor{emphasisred}{4.35\%} & 0.0123 & 0.0127 & \textcolor{emphasisred}{3.25\%} \\
& & $\text{NDCG}_{n}@100$ & 0.0100 & 0.0039 & \underline{0.0392} & \textbf{0.0402} & \textcolor{emphasisred}{2.56\%} & 0.0301 & 0.0322 & \textcolor{emphasisred}{6.98\%} & 0.0376 & 0.0388 & \textcolor{emphasisred}{3.20\%} & 0.0357 & 0.0368 & \textcolor{emphasisred}{3.08\%} \\
\midrule

\multirow{12}{*}{Toys} 
& \multirow{4}{*}{Overall} 
  & $\text{Recall}@5$    & 0.0056 & 0.0099 & 0.0416 & \underline{0.0427} & \textcolor{emphasisred}{2.65\%} & 0.0390 & 0.0409 & \textcolor{emphasisred}{4.88\%} & 0.0402 & 0.0417 & \textcolor{emphasisred}{3.74\%} & 0.0424 & \textbf{0.0430} & \textcolor{emphasisred}{1.42\%} \\
& & $\text{Recall}@100$   & 0.0452 & 0.0541 & 0.1679 & 0.1715 & \textcolor{emphasisred}{2.15\%} & 0.1053 & 0.1031 & -2.09\% & 0.1725 & \underline{0.1729} & \textcolor{emphasisred}{0.24\%} & 0.1685 & \textbf{0.1738} & \textcolor{emphasisred}{3.15\%} \\
& & $\text{NDCG}@5$     & 0.0039 & 0.0062 & 0.0231 & 0.0233 & \textcolor{emphasisred}{0.87\%} & \underline{0.0295} & \textbf{0.0307} & \textcolor{emphasisred}{4.07\%} & 0.0216 & 0.0225 & \textcolor{emphasisred}{4.17\%} & 0.0233 & 0.0236 & \textcolor{emphasisred}{1.29\%} \\
& & $\text{NDCG}@100$  & 0.0115 & 0.0153 & 0.0498 &0.0504 & \textcolor{emphasisred}{1.21\%} & 0.0437 & 0.0440 & \textcolor{emphasisred}{0.69\%} & 0.0501 &  \underline{0.0505} & \textcolor{emphasisred}{0.80\%} & 0.0500 & \textbf{0.0513} & \textcolor{emphasisred}{2.60\%} \\
\cmidrule{2-17}
& \multirow{4}{*}{Serendipity} 
  & $\text{Recall}_{s}@5$  & 0.0016 & \underline{0.0037} & 0.0016 & 0.0029 & \textcolor{emphasisred}{81.25\%} & 0.0033 & \underline{0.0037} & \textcolor{emphasisred}{12.13\%} & 0.0025 & \underline{0.0037} & \textcolor{emphasisred}{48.00\%} & \underline{0.0037} & \textbf{0.0041} & \textcolor{emphasisred}{10.82\%} \\
& & $\text{Recall}_{s}@100$ & 0.0177 & 0.0279 & 0.0316 & 0.0321 & \textcolor{emphasisred}{1.59\%} & 0.0242 & 0.0300 & \textcolor{emphasisred}{23.97\%} & 0.0308 & \textbf{0.0349} & \textcolor{emphasisred}{13.32\%} & 0.0284 & \underline{0.0329} & \textcolor{emphasisred}{15.85\%} \\
& & $\text{NDCG}_{s}@5$   & 0.0007 & \textbf{0.0025} & 0.0009 & 0.0016 & \textcolor{emphasisred}{77.78\%} & 0.0021 & \underline{0.0023} & \textcolor{emphasisred}{9.53\%} & 0.0013 & 0.0019 & \textcolor{emphasisred}{46.16\%} & 0.0017 & 0.0021 & \textcolor{emphasisred}{23.53\%} \\
& &$\text{NDCG}_{s}@100$ & 0.0040 & 0.0073 & 0.0064 & 0.0073 & \textcolor{emphasisred}{14.07\%} & 0.0061 & 0.0072 & \textcolor{emphasisred}{18.04\%} & 0.0068 & \textbf{0.0079} & \textcolor{emphasisred}{16.18\%} & 0.0064 & 0.0076 & \textcolor{emphasisred}{18.75\%} \\
\cmidrule{2-17}
& \multirow{4}{*}{Naive} 
  & $\text{Recall}_{n}@5$   & 0.0064 & 0.0110 & 0.0488 & \underline{0.0498} & \textcolor{emphasisred}{2.05\%} & 0.0454 & 0.0475 & \textcolor{emphasisred}{4.63\%} & 0.0470 & 0.0485 & \textcolor{emphasisred}{3.20\%} & 0.0494 & \textbf{0.0500} & \textcolor{emphasisred}{1.22\%} \\
& & $\text{Recall}_{n}@100$ & 0.0501 & 0.0588 & 0.1924 & 0.1966 & \textcolor{emphasisred}{2.19\%} & 0.1199 & 0.1163 & -3.01\% & \underline{0.1980} & 0.1977 & -0.16\% & 0.1937 & \textbf{0.1992} & \textcolor{emphasisred}{2.84\%} \\
& &$\text{NDCG}_{n}@5$  & 0.0045 & 0.0069 & 0.0271 & 0.0272 & \textcolor{emphasisred}{0.37\%} & \underline{0.0344} & \textbf{0.0358} & \textcolor{emphasisred}{4.07\%} & 0.0253 & 0.0262 & \textcolor{emphasisred}{3.56\%} & 0.0272 & 0.0274 & \textcolor{emphasisred}{0.74\%} \\
& &$\text{NDCG}_{n}@100$ & 0.0129 & 0.0167 & 0.0576 & \underline{0.0582} & \textcolor{emphasisred}{1.05\%} & 0.0505 & 0.0506 & \textcolor{emphasisred}{0.20\%} & 0.0579 & \underline{0.0582} & \textcolor{emphasisred}{0.52\%} & 0.0578 & \textbf{0.0592} & \textcolor{emphasisred}{2.43\%} \\
\midrule

\multirow{12}{*}{$\text{SerenLens}_\text{Book}$} 
& \multirow{4}{*}{Overall} 
  & $\text{Recall}@5$    & 0.0003 & 0.0001 & 0.0021 & \underline{0.0024} & \textcolor{emphasisred}{14.29\%} & 0.0017 & 0.0019 & \textcolor{emphasisred}{11.77\%} & 0.0023 & \textbf{0.0031} & \textcolor{emphasisred}{34.79\%} & 0.0021 & 0.0021 & -\\
& & $\text{Recall}@100$   & 0.0023 & 0.0030 & 0.0065 &\underline {0.0076} & \textcolor{emphasisred}{16.93\%} & 0.0038 & 0.0053 & \textcolor{emphasisred}{39.48\%} &0.0073 & \textbf{0.0090} & \textcolor{emphasisred}{23.29\%} & 0.0060 & 0.0063 & \textcolor{emphasisred}{5.00\%}\\
& & $\text{NDCG}@5$     & 0.0002 & 0.0001 & 0.0011 & 0.0013 & \textcolor{emphasisred}{18.19\%} & 0.0013 & \underline{0.0016} & \textcolor{emphasisred}{23.08\%} & 0.0013 & \textbf{0.0017 }& \textcolor{emphasisred}{30.77\%} &0.0011 & 0.0011 & - \\
& & $\text{NDCG}@100$  & 0.0006 & 0.0006 & 0.0021 &\underline{0.0024} & \textcolor{emphasisred}{14.29\%} & 0.0017 & 0.0023 & \textcolor{emphasisred}{35.30\%} & \underline{0.0024} & \textbf{0.0028} & \textcolor{emphasisred}{16.67\%}  & 0.0019 &0.0020 & \textcolor{emphasisred}{5.26\%} \\
\cmidrule{2-17}
& \multirow{4}{*}{Serendipity} 
  & $\text{Recall}_{s}@5$  & 0.0000 & \underline{0.0002} & \underline{0.0002} & \underline{0.0002} & -  & \underline{0.0002} & \underline{0.0002} & - & \textbf{0.0004} & \textbf{0.0004} & -&  \underline{0.0002} & \underline{0.0002} & - \\
& & $\text{Recall}_{s}@100$ & 0.0017 & \textbf{0.0038 }& 0.0011 &  0.0017 & \textcolor{emphasisred}{54.55\%} & 0.0006 & 0.0009 & \textcolor{emphasisred}{50.00\%} & 0.0015 & \underline{0.0030} & \textcolor{emphasisred}{100.00\%} &  0.0009 & 0.0015 & \textcolor{emphasisred}{66.67\%} \\
& & $\text{NDCG}_{s}@5$   & 0.0000 & \underline{0.0001} & \underline{0.0001} & \underline{0.0001} & - & \textbf{0.0002} & \textbf{0.0002} & -  & \textbf{0.0002} & \textbf{0.0002} & - &  \underline{0.0001} & \underline{0.0001} & -  \\
& &$\text{NDCG}_{s}@100$ & 0.0003 & \textbf{0.0008} & 0.0003 & 0.0004 & \textcolor{emphasisred}{33.34\%} & 0.0002 & 0.0003 & \textcolor{emphasisred}{50.00\%} & 0.0004 & \underline{0.0007} & \textcolor{emphasisred}{75.00\%} & 0.0003 & 0.0004 & \textcolor{emphasisred}{33.34\%}\\
\cmidrule{2-17}
& \multirow{4}{*}{Naive} 
  & $\text{Recall}_{n}@5$   & 0.0003 & 0.0001& 0.0026 & \underline{0.0029} & \textcolor{emphasisred}{11.54\%} &  0.0020 & 0.0025 & \textcolor{emphasisred}{25.00\%}  & 0.0028 &\textbf{ 0.0037} & \textcolor{emphasisred}{32.15\%} & 0.0026 & 0.0025 & -3.85\% \\
& & $\text{Recall}_{n}@100$ & 0.0024 & 0.0028 & 0.0079 & \underline{0.0091} & \textcolor{emphasisred}{15.19\%} &  0.0046 & 0.0063 & \textcolor{emphasisred}{36.96\%} & 0.0088 & \textbf{0.0105 }& \textcolor{emphasisred}{19.32\%} & 0.0072 & 0.0075 & \textcolor{emphasisred}{4.17\%} \\
& &$\text{NDCG}_{n}@5$  & 0.0002 & 0.0001 & 0.0013 & 0.0015 & \textcolor{emphasisred}{15.39\%} & 0.0016 & \textbf{0.0020} & \textcolor{emphasisred}{25.00\%} &  0.0016 & \textbf{0.0020} & \textcolor{emphasisred}{25.00\%} &  0.0013 & 0.0013 & -\\
& &$\text{NDCG}_{n}@100$ & 0.0006 & 0.0006 & 0.0026 & \underline{0.0029} & \textcolor{emphasisred}{11.54\%} & 0.0021 & 0.0028 & \textcolor{emphasisred}{33.34\%}  & 0.0028 & \textbf{0.0034} & \textcolor{emphasisred}{21.43\%} & 0.0023 & 0.0024 & \textcolor{emphasisred}{4.35\%} \\
\bottomrule
\end{tabular}
}
\label{main_results}
\vspace{-0.2cm}
\end{table*}

\subsubsection{Implementation details}
For the involved LLMs, we use Qwen3-235B-A22B-Instruct\footnote{\url{https://huggingface.co/Qwen/Qwen3-235B-A22B-Instruct-2507}} as the teacher LLM and Qwen3-4B-Thinking\footnote{\url{https://huggingface.co/Qwen/Qwen3-4B-Thinking-2507}} as the student LLM. 
Besides, Qwen3-8B-Embedding\footnote{\url{https://huggingface.co/Qwen/Qwen3-Embedding-8B}} is adopted as the semantic encoder $f_{enc}$. 
For student LLM training, the supervised fine-tuning uses a learning rate of $1\times10^{-5}$ and a batch size of 128. 
The reinforcement learning is implemented with the OpenRLHF framework\footnote{\url{https://github.com/OpenRLHF/OpenRLHF}}, where each prompt is associated with a group of 16 sampled responses for GRPO optimization.
For sequential recommender training, the backbone model is trained with a learning rate of $1\times10^{-3}$ and a batch size of 128. 
We adopt an early-stopping strategy with a patience of 30 epochs to ensure sufficient optimization. 
RESELL is initialized from the corresponding pretrained backbone model and then fine-tuned with a learning rate of $1\times10^{-4}$. 
\subsection{Metrics}
To comprehensively evaluate our proposed framework, we use metrics from four distinct perspectives. 

\header{Overall Relevance Metrics}
$\text{Recall}@N$ and $\text{NDCG}@N$ on the whole test set are used to measure the overall top-$N$ recommendation accuracy.

\header{Serendipity Metrics} Following previous works \cite{10.1145/3664190.3672521,10.1145/3539618.3591787,xi2025burstingfilterbubbleenhancing}, we utilize $\text{Recall}_{s}@N$ and $\text{NDCG}_{s}@N$ on the filtered serendipity test set to evaluate the model's capability of recommending serendipitous items. The serendipity test set is filtered using Eq.(\ref{eq:filter}).

\header{Naive Metrics (Non-Serendipity)}
To enable a more granular analysis of our method, we also introduce $\text{Recall}_{n}@N$ and $\text{NDCG}_{n}@N$, evaluated on the non-serendipitous interactions, to measure the model’s performance of providing common recommendation. 
The non-serendipitous test set is filtered by selecting interactions with high proximity scores.

\header{Unseen Net Gain Ratio (UNGR@N)} 
To further examine whether RESELL truly enhances the model's ability to recommend novel and serendipitous items, we introduce $\mathrm{UNGR}@N$, which is calculated based on whether the category label of the recommended item has ever appeared in the user's recent interaction history.
The UNGR metric is defined as:
\[
\small
\mathrm{UNGR}@N =
\frac{
\sum\limits_{u\in\mathcal U}
\left(
\mathds{1}(v\in R_u^{ft}(N))
-
\mathds{1}(v\in R_u^{ori}(N))
\right)
\mathds{1}(c(v)\notin C_u)
}{
\sum\limits_{u\in\mathcal U}
\left(
\mathds{1}(v\in R_u^{ft}(N))
-
\mathds{1}(v\in R_u^{ori}(N))
\right)
},
\]
where $\mathcal U$ is the test user set, $v$ is the ground-truth item, $R_u^{ori}(N)$ and $R_u^{ft}(N)$ are the top-$N$ recommendation lists generated by the sequential recommender before and after RESELL fine-tuning, respectively.
$\mathds{1}(\cdot)$ denotes an indicator function, which equals 1 if the condition holds and 0 otherwise. 
$c(v)$ denotes the category label of the item $v$, and $C_u$ is the set of category labels that appeared in the user's historical interactions. 

This metric measures the proportion of recall improvement that is attributed to recommending items with unseen category labels.
A larger $\mathrm{UNGR}@N$ suggests that the fine-tuned recommender is more likely to recommend novel and serendipitous items.

\subsection{Performance Comparison (RQ1)}

Table \ref{main_results} shows the performance comparison on four datasets when incorporating RESELL on four backbone sequential recommenders. 
We can see that incorporating RESELL consistently improves all backbone models on the serendipity metrics across all datasets. For example, on ML-1M, the $\text{Recall}_{s}@5$ of SASRec, LightSANs, TTT4Rec, and Mamba4Rec increases by 14.43\%, 8.99\%, 16.15\%, and 11.95\%, respectively, while similarly strong gains are observed on the sparser Sports and Toys datasets. 
Notably, compared to PURS and SerenEnhance, the serendipity improvement of RESELL does not compromise general relevance, i.e., the fine-tuned models maintain, and in most cases slightly improve, performance on both the overall relevance and naive metrics. This shows that RESELL can effectively promote serendipity recommendation to break filter bubbles without weakening the backbone models' capability to capture users' inherent interests.


Table \ref{tab:ungr} shows the results of the UNGR metrics on the three datasets without serendipity annotations (ML-1M, Sports and Toys), further confirming that the performance gains of Table \ref{main_results} are genuinely attributed to recommending serendipitous items. Note that UNGR is not applied to $\text{SerenLens}_\text{Book}$, as its book category labels are too coarse-grained to serve as a reliable proxy for unexpectedness. Instead, to further break the limitation that existing serendipity recommendation methods are trained and evaluated under the same proxy-based criterion, we conduct an independent evaluation against the crowd-sourced serendipity-annotated interactions in $\text{SerenLens}_\text{Book}$. As shown in Table \ref{tab:seren_human}, RESELL consistently improves performance across backbone models, confirming that the improvements transfer beyond the proxy-defined evaluation setting to genuinely human-perceived serendipity.

To conclude, the proposed RESELL framework can effectively improve serendipity recommendation while maintaining overall recommendation accuracy, achieving the best results across different datasets and backbone models.

\begin{table}[htbp]
\centering
\caption{UNGR results on different datasets and backbone models.‘N.A.’ denotes cases where UNGR is undefined due to non-positive overall Recall gain.}
\label{tab:ungr}
\resizebox{\columnwidth}{!}{
\begin{tabular}{llcccc}
\toprule
Dataset & Metric & SASRec & LightSANS & TTT4Rec & Mamba4Rec \\
\midrule
\multirow{2}{*}{ML-1M}
& UNGR@5   & 87.65\%  & 81.67\%  & 121.18\% & 141.95\% \\
& UNGR@100 & 181.25\% & 153.51\% & 239.5\%  & 185.62\% \\
\midrule
\multirow{2}{*}{Sports}
& UNGR@5   & 82.93\%  & 92.68\%  & 97.37\%  & 41.18\% \\
& UNGR@100 & 92.54\%  & 111.19\% & 129.0\%  & 72.22\% \\
\midrule
\multirow{2}{*}{Toys}
& UNGR@5   & 105.88\%  & 66.67\%  & 79.17\%  & 77.78\% \\
& UNGR@100 & 101.72\%  & N.A.      & 650.00\% & 67.05\% \\
\bottomrule
\end{tabular}
}
\end{table}

\begin{table}[htbp]
\centering
\caption{Serendipity recommendation results evaluated on crowd-sourced annotated serendipitous interactions in $\textbf{SerenLens}_{\textbf{Book}}$ across different backbone models. The best and second-best results are highlighted in \textbf{bold} and \underline{underlined}, respectively. ``Improv.'' denotes the relative improvement of RESELL over the Base model, with \textcolor{emphasisred}{red values} indicating positive gains.}
\label{tab:seren_human}
\resizebox{\columnwidth}{!}{
\begin{tabular}{ll cccc}
\toprule
\textbf{Metric} & \textbf{} & \textbf{SASRec} & \textbf{LightSANs} & \textbf{TTT4Rec} & \textbf{Mamba4Rec} \\
\midrule
\multirow{3}{*}{$\text{Recall}@100$}
 & Base        & \textbf{0.0261} & 0.0112 & \underline{0.0224} & 0.0149 \\
  & RESELL      & \textbf{0.0261} & 0.0187 & \textbf{0.0261} & 0.0187 \\
  & Improv. & --     & \textcolor{emphasisred}{66.97\%} & \textcolor{emphasisred}{16.52\%} & \textcolor{emphasisred}{25.50\%} \\
\midrule
\multirow{3}{*}{$\text{NDCG}@100$}
  & Base        & 0.0075 & 0.0031 & \underline{0.0095} & 0.0061 \\
  & RESELL      & 0.0084 & 0.0056 &\textbf{0.0100} &0.0082 \\
  & Improv. & \textcolor{emphasisred}{12.00\%} & \textcolor{emphasisred}{80.65\%} & \textcolor{emphasisred}{5.26\%} & \textcolor{emphasisred}{34.43\%} \\
\bottomrule
\end{tabular}
}
\end{table}

\subsection{Ablation and Hyperparameter Study (RQ2)}
\begin{table}
  \centering
  \caption{Ablation study of Mamba4Rec+RESELL variants on the ML-1M dataset. The best results are highlighted in \textbf{bold}, and the second-best results are \underline{underlined}.}
  \vspace{-0.1cm}
  \label{tab:ablation}
  \renewcommand{\arraystretch}{1.2}
  \setlength{\tabcolsep}{3.5pt} 
  \resizebox{\columnwidth}{!}{
  \begin{tabular}{lcccccc}
    \toprule
    \multirow{2}{*}{Architecture} & \multicolumn{2}{c}{Overall} & \multicolumn{2}{c}{Serendipity} & \multicolumn{2}{c}{Naive} \\
    \cmidrule(lr){2-3} \cmidrule(lr){4-5} \cmidrule(lr){6-7}
    & $\text{Recall}@5$ & $\text{NDCG}@5$ & $\text{Recall}_{s}@5$ & $\text{NDCG}_{s}@5$  & $\text{Recall}_{n}@5$  & $\text{NDCG}_{n}@5$ \\
    \midrule
    Base & 0.1512 & 0.0962 & 0.0904 & 0.0563 & 0.1680 & 0.1071 \\
    w/o Sere Intent & \underline{0.1560} & \underline{0.0996} & \underline{0.0994} & \underline{0.0627} & \underline{0.1708} & 0.1093 \\
    w/o Align & 0.1537 & 0.0988 & 0.0901 & 0.0568 & 0.1705 & \textbf{0.1098} \\
    w/o InfoNCE & 0.0172 & 0.0108 & 0.0274 & 0.0168 & 0.0144 & 0.0092 \\
    \midrule
    \textbf{RESELL} & \textbf{0.1568} & \textbf{0.1002} & \textbf{0.1012} & \textbf{0.0643} & \textbf{0.1713} & \underline{0.1096} \\
    \bottomrule
  \end{tabular}
  }
\end{table}
\begin{figure}
    \centering
    \includegraphics[width=\columnwidth]{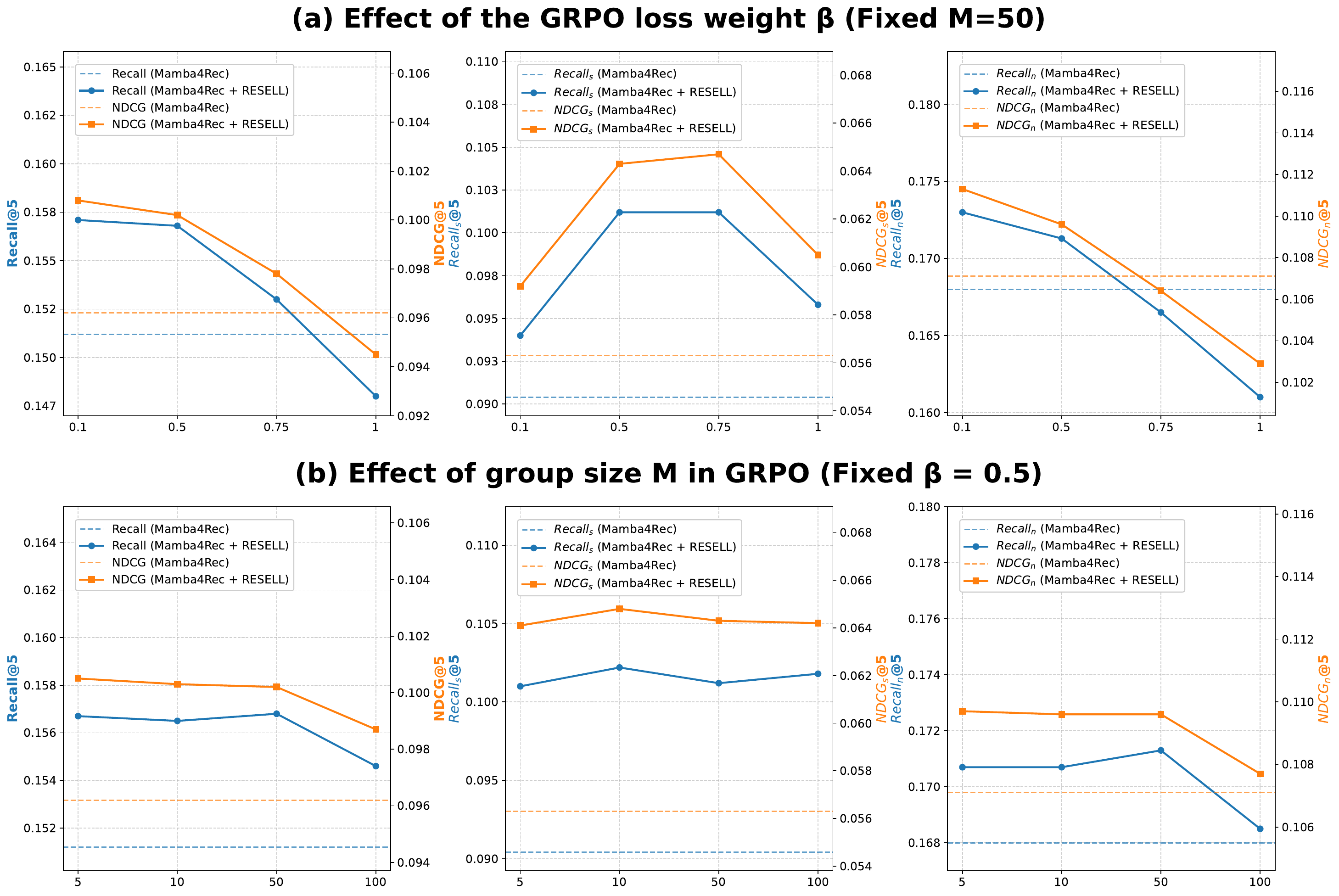} 
       \caption{Performance of Mamba4Rec+RESELL with different hyperparameters on the ML-1M dataset. (a) Effect of the GRPO loss weight $\beta$. (b) Impact of the group size $M$.}
    \label{fig:hyp}
    \vspace{-0.3cm}
\end{figure}

\subsubsection{Ablation Study}
To investigate the effectiveness of each module in our proposed framework, we design several variants of RESELL and conduct ablation studies on the ML-1M dataset. Results on other datasets lead to the same conclusion and are omitted due to space limitations. The variants are defined as follows:
\begin{itemize}[leftmargin=*]
    \item \textbf{Base}: The original Mamba4Rec backbone without the proposed  RESELL framework.
    \item \textbf{w/o Sere Intent}: This variant removes the \emph{Intent-Enhanced Representation Learning} module for item representations.
    \item \textbf{w/o Align}: This variant removes the \emph{Intent Alignment via RL} phase for the student LLM.
    \item \textbf{w/o InfoNCE}: This variant removes $\mathcal{L}_{\text{InfoNCE}}$ during the fine-tuning of the recommender.
\end{itemize}

Table \ref{tab:ablation} shows the results of the ablation study.
The results validate the necessity of each proposed module. Notably, removing collaborative fine-tuning (\textbf{w/o InfoNCE}) causes a catastrophic drop in overall performance, strongly proving that preserving collaborative signals is essential for maintaining the fundamental recommendation capability. Furthermore, without the reasoning alignment (\textbf{w/o Align}), serendipity metrics regress to Base model levels, demonstrating that alignment is crucial for translating LLM intents into effective item guidance. Finally, discarding intent-enhanced item representations (\textbf{w/o Sere Intent}) also degrades performance, confirming its importance in capturing nuanced user interests.


\subsubsection{Hyperparameter Study}
In this section, we investigate the impact of two core hyperparameters regarding \emph{Serendipitous Intent-Guided Recommender Fine-Tuning}, i.e., the weight  $\beta$ of the intent-guided GRPO loss and the group size $M$ in GRPO. 
Fig.~\ref{fig:hyp} shows the results of the hyperparameter study. 
We can see from Fig.~\ref{fig:hyp}(a) that increasing $\beta$ from 0.1 to 1.0 causes a continuous decline in relevance and naive metrics, while serendipity metrics exhibit an inverted U-shaped trend. This indicates that an excessively large $\beta$ overly prioritizes LLM intent guidance, thereby disrupting underlying collaborative signals, which then hurts the overall accuracy.
We can see from Fig.~\ref{fig:hyp}(b) that when $M$ increases from 50 to 100, the model experiences a precipitous drop in overall and naive metrics, confirming the necessity of maintaining serendipitous exploration within safe bounds.

\begin{figure}[htbp]
    \centering
    \includegraphics[
        width=0.95\columnwidth,
        trim=0cm 0.5cm 1.5cm 0.5cm,
        clip
    ]{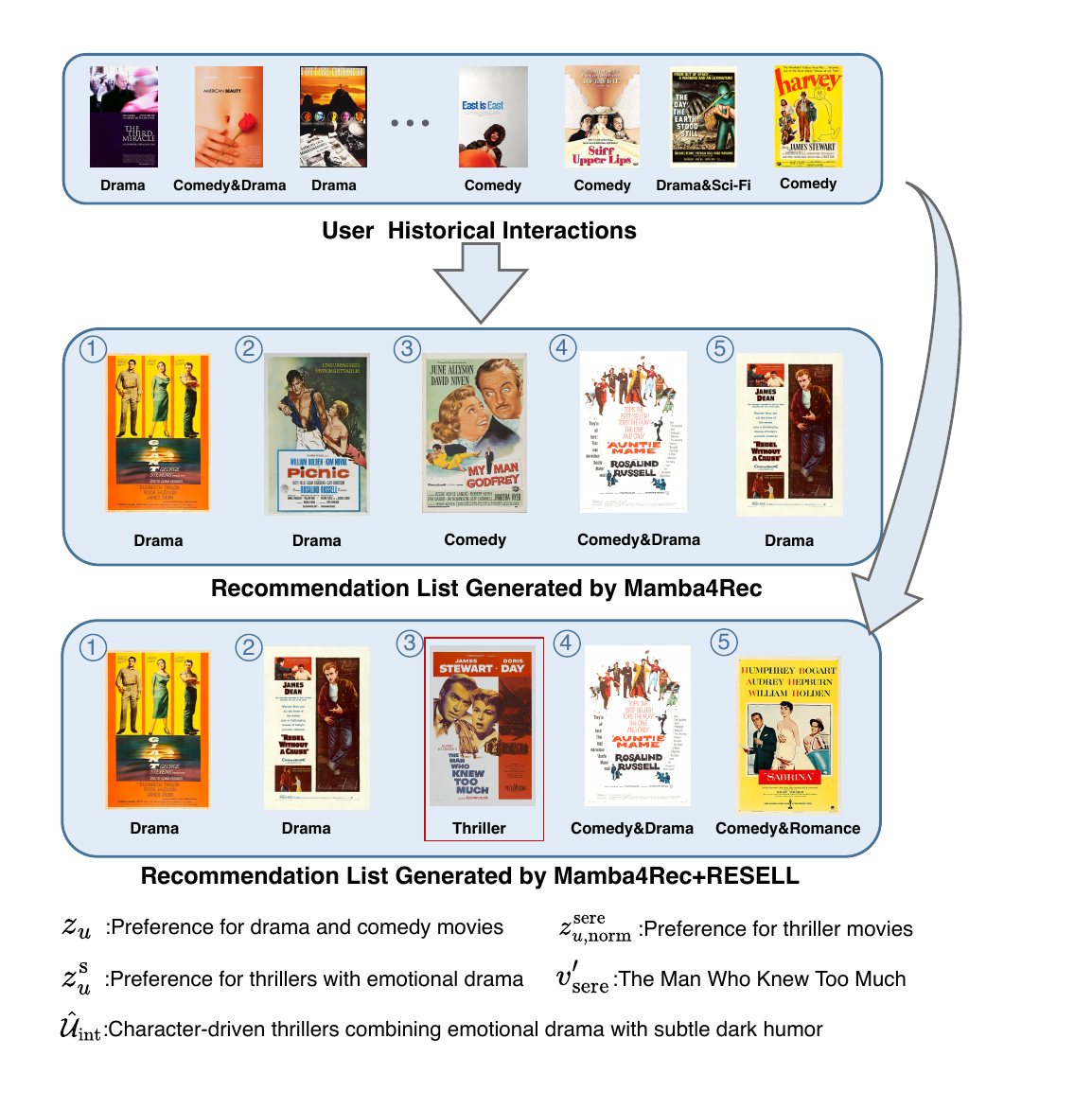}
    \caption{Top-5 recommendation lists generated by Mamba4Rec and Mamba4Rec+RESELL on ML-1M.}
    \label{fig:case}
    \vspace{-0.5cm}
\end{figure}
\subsection{Case study (RQ3)}

Fig.~\ref{fig:case} illustrates a case study to show how RESELL generates serendipity recommendation. 
As illustrated in Fig.~\ref{fig:case}, the user's historical interactions are dominated by ``Drama'' and ``Comedy''. Consequently, the base Mamba4Rec model captures this stable preference from collaborative signals, leading to a top-5 recommendation list heavily populated with these two genres. However, the user's actual next interaction is the movie ``The Man Who Knew Too Much (1956)'', categorized as ``Thriller''. 
The fine-tuned model of RESELL correctly predicts this item. Furthermore, three items in the top-5 list of RESELL align with those of the original model, indicating the user's inherent interests (``Drama'' and ``Comedy''). 
This demonstrates that RESELL can effectively balance serendipitous exploration with inherent collaborative preference learning.






\subsection{Mechanistic Analysis of RESELL (RQ4)}

To explain why RESELL improves serendipitous recommendation while
preserving users' established interests, we analyze its learning
mechanism from the perspective of the effective training distribution.


Let $\mathcal{P}_{\mathrm{train}}$ denote the training distribution of
user-item interactions, consisting of a non-serendipitous group
$\mathcal{P}_{norm}$ and a serendipitous group $\mathcal{P}_{sere}$,
with proportions $p_n$ and $p_s$, respectively. Since serendipitous
interactions are relatively sparse, we have:
\begin{equation}
\mathcal{P}_{\mathrm{train}}
=
p_n\mathcal{P}_{norm}
+
p_s\mathcal{P}_{sere}
\qquad
p_s \ll p_n.
\label{eq:group_decomposition}
\end{equation}
The in-batch InfoNCE objective used for sequential recommendation
can be viewed as empirical risk minimization (ERM)~\cite{2986916.2987018},
which minimizes the average loss over the observed training
interactions. Since $p_s\ll p_n$, the optimization is dominated by
non-serendipitous interactions. Consequently, the ERM-based collaborative objective primarily captures
users' established interests, represented as
$z_u=f_{\mathrm{ERM}}(\mathcal{H}_u)$, where $f_{\mathrm{ERM}}(\cdot)$ denotes the ERM-based collaborative interest extraction function and $z_u$ represents the user's established interest from frequent behaviors, e.g., a preference for drama and comedy movies in Fig.~\ref{fig:case}.


We posit that even when users generate non-serendipitous interactions, they may still possess latent, unexpressed serendipitous interests, denoted as $z_{u,\mathrm{norm}}^{\mathrm{sere}}$, e.g., a latent preference for thriller movies for the user in Fig.~\ref{fig:case}. To discover such latent serendipitous interests, RESELL leverages the retrieval-based serendipity reward on $\mathcal{P}_{sere}$ to optimize the LLM with GRPO, learning the capability of generating serendipitous intents from users' historical behaviors. This capability is applied to both $\mathcal{P}_{norm}$ and $\mathcal{P}_{sere}$ to generate \textit{reinforced serendipitous intents} $\hat{\mathcal{U}}_{\mathrm{int}}$, enabling the discovery of latent serendipitous interests from $\mathcal{P}_{norm}$ and lifting the original serendipity signal in $\mathcal{P}_{sere}$ from the item level to the interest-intent level. The reinforced serendipitous intent
$\hat{\mathcal{U}}_{\text{int}}$ is then used to identify items
$v_{\mathrm{sere}}'$ that are likely to induce a serendipitous response
for the user, thereby forming an additional distribution
$\mathcal{P}_{\mathrm{sere}}^{\mathrm{int}}$ through
Eq.~(\ref{eq:func_GRPO}), e.g., the intent ``Preference for
character-driven thrillers with emotional drama and dark humor'' identifies
\textit{The Man Who Knew Too Much} in Fig.~\ref{fig:case}.
Through the RESELL objective in Eq.~(\ref{eq:RESELL_LOSS}), the training
distribution in Eq.~(\ref{eq:group_decomposition}) is effectively
augmented as:
\begin{equation}
\begin{aligned}
\widetilde{\mathcal{P}}_{\mathrm{train}}
&=
p_n\mathcal{P}_{norm}
+
\left(
p_s\mathcal{P}_{sere}
+
\beta\mathcal{P}_{\mathrm{sere}}^{\mathrm{int}}
\right)
\\
&\Longrightarrow
p_n\mathcal{P}_{norm}
+
\tilde{p}_s\mathcal{P}_{sere},
\qquad
\tilde{p}_s > p_s.
\end{aligned}
\label{eq:resell_distribution}
\end{equation}
where $\beta>0$ controls the strength of the reinforced
serendipitous guidance, and the second line follows because
the intent generation capability is learned from $\mathcal{P}_{sere}$,
making $\mathcal{P}_{\mathrm{sere}}^{\mathrm{int}}$ an augmentation of $\mathcal{P}_{sere}$. Accordingly, the recommender learns to map each historical sequence to two complementary interests: $\mathcal{H}_u
\rightarrow
\left\{
z_u,
z_u^{\mathrm{s}}
\right\}$, where $z_u^{\mathrm{s}}$ captures the additional interest direction induced by the reinforced serendipitous intent, e.g., a preference for thrillers with emotional drama in Fig.~\ref{fig:case}.

Compared with the original training distribution, the augmented
distribution retains the original mass while adding mass to
serendipitous interest directions.
Therefore, RESELL preserves established interests while expanding the
effective learning space toward relevant but previously unexpressed
serendipitous interests.

%% file: sections/conclusion.tex
\section{Conclusion and Future Work}
In this paper, we have proposed RESELL, a model-agnostic framework that enhances sequential recommender with reinforced
serendipitous guidance from LLMs.
Extensive experiments demonstrate that RESELL effectively explores serendipitous items while preserving the exploitation of collaborative signals, without incurring inference overhead.
These results highlight the effectiveness and practical value of the proposed RESELL. 
For future work, we plan to deploy RESELL in an online video recommendation platform. Besides, integrating RESELL with recent generative recommenders is also a promising direction. 

%% file: sections/ethical_con.tex
\subsection*{Ethical Considerations}
RESELL aims to broaden users' interests by identifying relevant but previously under-explored serendipitous interests. Such exploration should remain consistent with user preferences and recommendation relevance, as excessive or inappropriate novelty may negatively affect the user experience. Since RESELL relies on historical interaction data and pre-trained LLMs, the inferred serendipitous interests may also inherit biases from these sources. In practical deployment, appropriate monitoring and evaluation are therefore important to ensure that serendipitous recommendations remain relevant and beneficial to users. All experiments in this study are conducted on publicly available datasets without personally identifiable information, and no additional sensitive user information is collected or exposed.


\begin{acks}
This work was supported by the Key Scientific and Technological Innovation Program of Shandong Province (No.~2025CXGC010108 and No.~2019JZZY010129), the Shandong Provincial Natural Science Foundation (ZR2022QF004, ZR2021QF129),
the National Natural Science Foundation of China
(62202271, 61902219, 61972234, 61672324, 62072279, 62102234, 62272274, 62672274), the National Key R\&D Program of China (2020YFB1406704, 2022YFC3303004), and the CCF-Kuaishou Large Model Explorer Fund
(No.~CCF-KuaiShou 2025009). All content represents the opinion of the authors, which is not
necessarily shared or endorsed by their respective employers
and/or sponsors.
\end{acks}